\documentclass[
10pt,
aps,
prx,
twocolumn,
preprintnumbers,
superscriptaddress,
floatfix,
longbibliography,
nofootinbib
]{revtex4-2}
\usepackage{amsmath,amssymb,amsthm}
\usepackage{hyperref}

\hypersetup{
  colorlinks=true,
  linkcolor=[rgb]{0.60,0.00,0.00},
  citecolor=[rgb]{0.00,0.00,0.60},
  urlcolor=[rgb]{0.00,0.00,0.60},
  setpagesize=false
}

\hypersetup{pdfauthor={Tomoya Hayata},pdftitle={Full-radius decoding of planar local stabilizer codes and distance-preserving destructive readout}}
\newtheorem{theorem}{Theorem}[section]

\newtheorem{lemma}[theorem]{Lemma}
\newtheorem{corollary}[theorem]{Corollary}
\newcommand{\wt}{\operatorname{wt}}

\begin{document}
\language=0\relax
\lefthyphenmin=2\relax
\righthyphenmin=3\relax

\preprint{RIKEN-iTHEMS-Report-26}
\title{Full-radius decoding of planar local stabilizer codes and distance-preserving destructive readout}
\author{Tomoya Hayata}
\email{hayata@keio.jp}
\affiliation{Department of Physics, Keio University School of Medicine, 4-1-1 Hiyoshi, Kohoku-ku, Yokohama 223-8521, Japan}
\affiliation{RIKEN Center for Interdisciplinary Theoretical and Mathematical Sciences (iTHEMS), RIKEN, Wako, Saitama 351-0198, Japan}

\begin{abstract}
Given local stabilizer generators, qubit coordinates, and an ideal syndrome for a distance-$d$ planar stabilizer code on $n$ qubits, our deterministic decoder corrects every Pauli error of weight below $d/2$ in time $n^{O(qr^2)}$, where $q$ bounds the number of qubits per lattice point and $r$ bounds the check range. For planar local Calderbank--Shor--Steane (CSS) codes encoding one logical qubit with identical $X$- and $Z$-check spaces, a polynomial-time parity rule uses the correction radius to attain, among binary decoders that correct every error within that radius, the smallest leading failure coefficient under independent bit flips. For destructive readout of any planar local CSS code, repeated tree verification of Shor-type cat ancillas preserves the distance of direct readout through any number of extraction rounds. From the verification records and final data bits, we recover every logical bit in the measured basis whenever fewer than $d/2$ faults occur in total.
\end{abstract}
\maketitle

\section{Introduction}
In a distance-$d$ stabilizer code, any two Pauli errors of weight below $d/2$ with the same syndrome differ by a stabilizer. The syndrome therefore determines how to restore the encoded state up to the correction radius $t=\lfloor(d-1)/2\rfloor$. Can a decoder find a recovery efficiently for every such error?

For the toric code, Delfosse and Nickerson give an almost-linear-time decoder that corrects every Pauli error of weight below $d/2$~\cite{dn}. Projection and restriction decoders for the color codes of Bomb\'in and Martin-Delgado~\cite{bombin} exploit the geometry of their checks~\cite{projection,restriction}. Sahay and Brown exhaustively verified full-radius binary correction through distance 13 for a modified decoder that compares inequivalent recoveries~\cite{sahay}. Walters and Turner show that for the hexagonal color code without a promise on the binary error weight, deciding the logical parity of a minimum-weight correction is NP-hard~\cite[Theorem 3]{hardness}. Gu, Wang, and Kubica also prove minimum-weight decoding hardness for the color code under binary noise and the surface code under general Pauli noise~\cite{guhard}. Walters gives a polynomial-time approximation scheme for the planar $6.6.6$ color code~\cite{walters}; Gu, Wang, and Kubica give one for two-dimensional translationally invariant topological stabilizer codes~\cite{gu}. For each fixed $0<\varepsilon<1$, choosing the approximation accuracy sufficiently high guarantees correction through $(1-\varepsilon)d/2$ in the respective setting.

We construct a deterministic polynomial-time decoder that attains the full correction radius for planar stabilizer codes with bounded qubit density and bounded check range (Theorem~\ref{thm:fullpoly}). Its inputs are the local generators, the qubit coordinates, and the ideal syndrome. The decoder need only find a correction with the measured syndrome whose product with the true error is a stabilizer. This product has zero syndrome, so it suffices to show that, up to multiplication by stabilizers, it has weight below $d$.

The decoder works recursively on rectangles. To split a rectangle, it tries disjoint strips of width $r$, where $r$ bounds the check range. A check cannot touch the regions on both sides of such a strip. Fixing the Paulis on the strip therefore lets the decoder solve the two remaining rectangles independently. On each strip it tries only assignments of bounded weight, keeping the number of trials polynomial in the strip length.

Small rectangles are solved directly. An erasure-correctable rectangle can also be closed by solving its syndrome equations with the exterior Paulis fixed. The cost of a decomposition counts the assigned Pauli weight on strips and directly solved rectangles. For each closed rectangle, stabilizer cleaning allows us to add just the number of exterior qubits that share a check with it~\cite{cleaning}. For a true error of weight $\nu<d/2$, whenever the proof requires a cut, at least one candidate strip has error weight within the search limit. For uncorrectable rectangles, this follows by averaging over disjoint strips using the perimeter bound derived in Appendix~\ref{app:rectangle-bound} from the square criterion of Haah and Preskill~\cite{haahpreskill}. The search thus includes a decomposition of cost at most $\nu$. Since the decoder chooses a minimum-cost decomposition, cleaning bounds the residual weight modulo stabilizers by $2\nu<d$.

What happens at the very next error weight? At distance $d=2t+1$, an error on any $t$ qubits in the support of a minimum-weight binary logical operator has the same syndrome as the error on the complementary $t+1$ qubits~\cite[Sec.~VII]{hardness}. Correcting the former forces failure on the latter. For a Calderbank--Shor--Steane (CSS) code encoding one logical qubit with identical $X$- and $Z$-check spaces, the weight-parity criterion of Tansuwannont and Leung~\cite{tansuwannontleung2021parity,tansuwannontleung2022capped} distinguishes the two logical classes of a binary syndrome. For planar local codes of this type, knowledge of the correction radius $t$ lets us use this parity distinction to construct a polynomial-time rule that fails on a weight-$(t+1)$ error exactly when its support is contained in the support of a minimum-weight binary logical operator (Corollary~\ref{cor:forced}). Under independent bit flips of probability $p$, the number of distinct failing error supports of size $t+1$ is the smallest possible coefficient of $p^{t+1}$ among binary decoders that correct every error of weight at most $t$. The rule does not require a minimum-weight correction for the given syndrome.

We next consider how to obtain an exact syndrome for spatial decoding when both check extraction and the final data measurements can be faulty. In topological memories, comparing syndrome measurements across rounds helps distinguish data errors from measurement errors~\cite{dennis}. For triangular color codes, Chamberland and coauthors prove that 1-flag measurement circuits suffice to preserve full distance~\cite{flags}. Chamberland and Beverland give sufficient conditions for flag correction at arbitrary distance~\cite{cbflag}, and Chao and Reichardt construct flag circuits for every stabilizer code~\cite{crflag}. In destructive readout, the final measurement of every data qubit supplies an additional record. To use it for spatial decoding, we must account for a single extraction fault that can propagate from an ancilla to several data qubits.

To track this propagation, we use Shor-type ancillas~\cite{shor,divshor}. DiVincenzo and Aliferis showed how decoding an ancilla after data coupling can identify propagated errors~\cite{da}. Brooks and Preskill used repeated pair-parity measurements on a cat state to choose its Pauli frame~\cite{brooks}.

For destructive readout of a CSS code, we infer the frames from the ancilla pair parities and apply them to the final data bits measured in the chosen basis. Comparing the check parities of the adjusted word with their ideal values gives the exact syndrome of the residual binary error. Up to stabilizers, this error has weight at most the total number of faults. Whenever fewer than $d/2$ faults occur, one call to the spatial decoder followed by evaluation of the logical parities recovers every logical bit in that basis (Theorem~\ref{thm:readout}). Let $d_X$ and $d_Z$ denote the minimum weights of logical $X$ and $Z$ operators, respectively. These are the circuit distances for destructive $Z$ and $X$ readout, so when $d_X=d_Z$ the decoder attains the full circuit radius in both bases.

\section{Polynomial-time decoding from an ideal syndrome}
\subsection{Planar full-radius recovery}
For a code on $n$ physical qubits, we represent Pauli operators modulo phase by vectors in $\mathbb F_2^{2n}$. Let $S\subseteq\mathbb F_2^{2n}$ denote the stabilizer space and $\mathcal N=S^\perp$ its symplectic orthogonal. For a Pauli error $e$, its weight $\wt(e)$ is the number of qubits on which it acts as $X$, $Y$, or $Z$. The ideal syndrome $s$ records which supplied generators anticommute with $e$. A correction $c$ of syndrome $s$ succeeds exactly when $ec\in S$.

\begin{theorem}[Planar full-radius recovery]\label{thm:fullpoly}
Consider a distance-$d$ stabilizer code encoding at least one logical qubit. Place its $n$ qubits at supplied coordinates in $\{0,\ldots,L\}^2$, where $L=\mathrm{poly}(n)$, with at most $q$ qubits per lattice point. Suppose the supplied generating set for $S$ has polynomial size and the support of each generator has diameter at most $r$ in the maximum norm, where $r$ is a positive integer. Then there is a deterministic algorithm that takes the generators, the qubit coordinates, and the ideal syndrome and corrects every Pauli error of weight at most $t$. The algorithm does not require $d$ as input. Its worst-case bit complexity is $n^{O(qr^2)}$ for fixed polynomial bounds on $L$ and the number of supplied generators.
\end{theorem}

\paragraph{Correctable rectangles and cleaning}
Let $R$ denote the qubits in a coordinate rectangle and $\Gamma(R)$ the exterior qubits that share a generator with a qubit in $R$. Write $V_R$ for the space of Paulis supported on $R$. Erasure of $R$ is correctable exactly when $R$ supports no nontrivial logical Pauli. Equivalently, every Pauli supported on $R$ that commutes with all stabilizers must itself be a stabilizer. We test this inclusion, $\mathcal N\cap V_R\subseteq S$, by binary elimination. When this inclusion holds, the cleaning lemma allows us to clear any $z\in\mathcal N$ on $R$ by multiplying by a stabilizer~\cite{cleaning}. Express that stabilizer in the supplied generators and retain only factors that touch $R$. Their product still clears $z$ on $R$, and every exterior qubit it changes lies in $\Gamma(R)$.

\paragraph{Recursive construction}
A layer is a row or column of lattice points. For a nonempty rectangle $R$, let $\ell$ be its longer side length in layers. A state of the dynamic program consists of $R$ and a Pauli assignment on $\Gamma(R)$. An empty region has cost zero. For a nonempty region, the internal assignment must reproduce the measured syndrome of every generator touching $R$ with the exterior Paulis fixed. The state cost is the minimum over the following choices. An infeasible choice has infinite cost.

\begin{enumerate}
\item For $\ell<2r$, enumerate internal assignments satisfying the incident checks and charge the minimum internal weight.
\item For a correctable rectangle, solve the incident equations with the exterior fixed. If consistent, retain any internal solution and charge $|\Gamma(R)|$, the number of qubits in this exterior boundary.
\item For $\ell\ge2r$, divide the longer coordinate into disjoint blocks of $r$ consecutive layers, ignoring a final incomplete block. Each block defines a strip spanning the other coordinate. For each strip, try every Pauli assignment of weight at most $K=8qr^2$ on that strip. Add the weight of the assignment to the minimum costs of the two remaining rectangles.
\end{enumerate}
For each state the decoder stores the minimum cost and the choice that attains it, breaking ties deterministically. A rectangle where it chooses closure is a closed leaf.

When both children are nonempty, their nearest layers are $r+1$ apart along the cut coordinate. Thus no generator touches both children. For each generator that meets $R$ only on the strip, the strip assignment and the fixed exterior Paulis determine its syndrome bit. Discard the assignment if that bit disagrees with the input syndrome. Pass each remaining check that meets $R$ to the unique child it touches. All exterior values needed by that child come from the parent boundary or the strip. Thus any finite-cost decomposition at the root yields a correction with syndrome $s$. Write $F(s)$ for the minimum root cost.

\paragraph{Bounding the cost by the error weight}
Fix a true error $e$ with $\wt(e)<d/2$, and write $\nu_R=\wt(e|_R)$. We show by induction on rectangle size that the minimum cost for $R$ is at most $\nu_R$ whenever its exterior assignment agrees with $e$.

If the longer side $\ell$ is less than $2r$, the direct search includes the true assignment $e|_R$, of weight $\nu_R$. If $R$ is correctable and $|\Gamma(R)|\le\nu_R$, closure also gives the required bound, since $e|_R$ satisfies the incident equations and closure costs $|\Gamma(R)|$.

It remains to find a split when $\ell\ge2r$ and closure is unavailable or costs more than $\nu_R$. First suppose $R$ is correctable. Since $\Gamma(R)$ lies within $r$ layers of $R$, whose side lengths are $\ell_x,\ell_y\le\ell$,
\begin{align}
\nu_R<|\Gamma(R)|\le q[(\ell_x+2r)(\ell_y+2r)-\ell_x\ell_y]\le4qr(\ell+r) .
\end{align}
If $R$ is uncorrectable, Appendix~\ref{app:rectangle-bound} gives $d\le4qr(\ell+2r)$. Then $\nu_R\le\wt(e)<d/2\le2qr(\ell+2r)\le4qr\ell$, since $2r\le\ell$.

In either case $\nu_R<4qr(\ell+r)$. There are $m=\lfloor\ell/r\rfloor\ge2$ disjoint strips. Since $\ell<(m+1)r$ and $m+2\le2m$, we have $\nu_R<4qr^2(m+2)\le mK$. If every strip contained at least $K$ errors, $R$ would contain at least $mK$ errors. Thus some strip $B$ contains fewer than $K$ errors. The trial with assignment $e|_B$ fixes both child boundaries to their true Paulis, inherited from $B$ and the parent boundary. Denote these children by $R_1,R_2$ and their minimum costs by $C_1,C_2$. By induction, $C_i\le\nu_{R_i}$. The cost of this trial therefore satisfies
\begin{align}
\wt(e|_B)+C_1+C_2\le\wt(e|_B)+\nu_{R_1}+\nu_{R_2}=\nu_R ,
\end{align}
where the equality follows because $B,R_1,R_2$ partition $R$. The recursion takes the minimum over all trials, so its cost is at most $\nu_R$. At the root this gives $F(s)\le\wt(e)$.

\paragraph{What the cost certifies}
Let $c$ be the correction reconstructed from any decomposition of finite cost $F$. For every error $e$ with the measured syndrome, the product $ec$ lies in $\mathcal N$. We bound the weight of a representative of $ec$ modulo $S$ by cleaning it on the closed leaves. No generator touches two distinct closed leaves, since their lowest common branching node separates them by a strip. The cleaning factors retained for one leaf thus act trivially on every other closed leaf, so successive cleanings preserve the leaves already cleared. After cleaning, the product is trivial on every closed leaf. Elsewhere its support is contained in the union of the support of $e$, the support of $c$ on strips and directly solved leaves, and the exterior boundaries of closed leaves. The cost $F$ includes the weight of $c$ on those strips and directly solved leaves and the charge $|\Gamma(R)|$ for each closed leaf $R$. The resulting representative therefore has weight at most $\wt(e)+F$. In particular,
\begin{align}
\wt(e)+F<d \quad\Longrightarrow\quad ec\in S .
\end{align}
For the minimum-cost correction and any error within the radius, the preceding induction gives $\wt(e)+F(s)\le2\wt(e)<d$, so the correction succeeds.

\paragraph{Worst-case work}
The decoder starts at the root with an empty exterior assignment and memoizes only states reached by the recursion. On each side of the current rectangle $R$, only the most recent cut that set that side can contribute exterior values. Its width-$r$ strip puts any older strip that set the same side at coordinate distance at least $r+1$ from $R$, outside $\Gamma(R)$ even at a corner. At most four strips therefore contribute, each with weight at most $K$, so the exterior assignment has weight at most $4K$.

There are $O(L^4)$ rectangles and at most $\sum_{j=0}^{4K}\binom nj3^j$ exterior assignments per rectangle. Each state tries $O(L)$ strips with at most $\sum_{j=0}^{K}\binom nj3^j$ assignments each. Since $\binom nj\le n^j$, for $n\ge1$ and any integer $\mu\ge0$ we have
\begin{align}
\sum_{j=0}^{\mu}\binom nj 3^j
\le \sum_{j=0}^{\mu}(3n)^j
\le \frac{3n}{3n-1}(3n)^\mu
\le \tfrac32(3n)^\mu .
\end{align}
Taking $\mu=4K$ for the exterior assignments and $\mu=K$ for the strip assignments bounds their counts by $\tfrac32(3n)^{4K}$ and $\tfrac32(3n)^K$, respectively. Multiplying the state count by the number of trials per state gives $O(L^5(3n)^{5K})$ trials for fixed $K=8qr^2$. A directly solved leaf has at most $4qr^2=K/2$ qubits, so direct enumeration tests at most $4^{K/2}$ assignments. The remaining work per trial is polynomial in $n$ with degree independent of $K$. Since $L$ is polynomial in $n$, including reconstruction gives the stated $n^{O(qr^2)}$ bound on every syndrome. If the root cost is infinite, the decoder reports failure. This proves Theorem~\ref{thm:fullpoly}.

\subsection{Binary decoding at and beyond the correction radius}
We consider a planar CSS code satisfying the hypotheses of Theorem~\ref{thm:fullpoly}. We assume that the code encodes one logical qubit and that its $X$- and $Z$-check spaces coincide. Let $H$ be a local check matrix for this common space. For one binary error component, a correction of syndrome $s$ is a binary word $c$ satisfying $Hc=s$, with addition modulo two. The triangular $6.6.6$ and $4.8.8$ patches have this check structure~\cite{sahay,landahl488}. Assigning each vertex periodically to an incident unit cell gives bounded qubit density and check range in the integer coordinates of the cells. Section~\ref{sec:discussion} gives explicit coordinates for the $6.6.6$ patch with $q=1$ and $r=2$. The following lemma specializes the weight-parity criterion of Ref.~\cite[Lemma~1]{tansuwannontleung2022capped} to this setting. Write $t=\lfloor(d-1)/2\rfloor$ for the correction radius.

\begin{lemma}[Logical parity]\label{lem:parity}
Every CSS code that encodes one logical qubit and has identical $X$- and $Z$-check spaces has odd distance $d$ and satisfies the following parity rule. Two binary corrections with equal syndrome are logically equivalent exactly when their weights have the same parity. For a fixed syndrome, all corrections of weight at most $t$ have the same parity.
\end{lemma}
\begin{proof}
The quotient $\ker H/\operatorname{row} H$ has dimension one. CSS commutation makes the common row space self-orthogonal, so every row has even weight and the all-ones vector $\mathbf{1}$ lies in $\ker H$. Since $n-2\operatorname{rank}H=1$, $n$ is odd. Thus $\mathbf{1}$ has odd weight and represents the nonzero class. Every word in that class has odd weight. Its lightest representatives have weight $d$ because the two CSS check spaces coincide. For two corrections of the same syndrome, their sum lies in $\ker H$ and has even weight exactly when their parities agree. Thus equal parity is equivalent to their sum belonging to $\operatorname{row}H$. In particular, two corrections of weight at most $t$ with the same syndrome differ on at most $2t<d$ qubits, so their sum is a stabilizer and their parities agree.
\end{proof}

\paragraph{Binary recurrence}
Use the closure test $\mathcal N\cap V_R\subseteq S$ of Theorem~\ref{thm:fullpoly} and restrict strip assignments and internal solutions to the binary component under consideration. Write $F_{\mathrm{bin}}(s)$ for the minimum root cost. The strip argument gives $F_{\mathrm{bin}}(s)\le\wt(e)$ whenever $\wt(e)\le t$, since the true strip assignments in the induction are binary. To describe the residual error, fix a binary decomposition of finite cost $F$ with correction $c$, and let $U$ be the union of its closed leaves. For each error $e$ of the same syndrome, use the cleaning construction above, projected onto this CSS component, to choose $h\in\operatorname{row}H$ such that $z'=e+c+h$ vanishes on $U$. Extending restrictions by zero, we can write
\begin{align}
 z'=e|_{U^c}+\rho,\qquad \rho=(c+h)|_{U^c}.
\end{align}
The cost $F$ includes the weight of $c$ outside $U$ and the boundary charge $|\Gamma(R)|$ for each closed leaf $R$. Outside $U$, the cleaning word $h$ is supported on the union of these boundaries. Hence $\wt(\rho)\le F$.

\begin{corollary}[Binary spatial decoder]\label{cor:binary}
If $F_{\mathrm{bin}}(s)$ is finite, the decoder returns a correction $c$ with $Hc=s$. For every $e$ with $He=s$, $\wt(e)+F_{\mathrm{bin}}(s)<d$ implies $e+c\in\operatorname{row}H$. If $\wt(e)\le t$, then $F_{\mathrm{bin}}(s)\le\wt(e)$ and the correction succeeds. The decoder runs in deterministic polynomial time.
\end{corollary}
\begin{proof}
Taking $F=F_{\mathrm{bin}}(s)$ in the bound on $\rho$ gives a representative of weight at most $\wt(e)+F_{\mathrm{bin}}(s)$. Below distance $d$ it is a stabilizer. For $\wt(e)\le t$ this bound is at most $2t<d$. Restricting the assignments to binary words preserves the polynomial state and trial bounds of Theorem~\ref{thm:fullpoly}.
\end{proof}

\begin{corollary}[Optimal binary decisions at the first unprotected weight]\label{cor:forced}
Given the correction radius $t=(d-1)/2$, use the following rule. For each binary syndrome with $F_{\mathrm{bin}}(s)\le t$, return the correction from Corollary~\ref{cor:binary}. Otherwise return a syndrome-consistent word of parity $(t+1)\bmod2$. This deterministic polynomial-time decoder corrects all errors through $t$. Its failing supports of weight $t+1$ are exactly the $(t+1)$-subsets of the supports of minimum-weight binary logical words.
\end{corollary}
\begin{proof}
If $\wt(e)\le t$, Corollary~\ref{cor:binary} gives $F_{\mathrm{bin}}(s)\le\wt(e)\le t$, so the decoder uses the first branch. Its correction succeeds because $\wt(e)+F_{\mathrm{bin}}(s)\le 2t<d$.

Now let $E$ be the support of a weight-$(t+1)$ error $e$. When $F_{\mathrm{bin}}(s)>t$, solve $Hc=s$ by binary elimination. If $\wt(c)$ and $t+1$ have different parity, replace $c$ by $c+\mathbf{1}$. This preserves the syndrome because $H\mathbf{1}=0$ and reverses the parity because $n$ is odd. The resulting correction has the same syndrome and parity as the error, so it succeeds by Lemma~\ref{lem:parity}.

It remains to characterize failures when $F_{\mathrm{bin}}(s)\le t$. If the returned correction $c$ has the wrong logical class, consider the representative $z'=e|_{U^c}+\rho$. It is a nontrivial logical word and $\wt(\rho)\le F_{\mathrm{bin}}(s)$. Consequently
\begin{align}
d\le\wt(z')\le |E\setminus U|+\wt(\rho)\le (t+1)+t=d .
\end{align}
Equality requires $E\cap U=\varnothing$, $\wt(\rho)=t$, and no overlap between $E$ and $\operatorname{supp}(\rho)$. Hence $\operatorname{supp}(z')=E\sqcup\operatorname{supp}(\rho)$ is a minimum-weight logical support containing $E$.

Conversely, suppose $E$ is contained in a minimum-weight logical support $\Lambda$. The complementary error on $\Lambda\setminus E$ has weight $t$. The two errors sum to the logical word, so they have the same syndrome but differ by a nontrivial logical operator. The decoder returns the same correction for both errors. Since it corrects the weight-$t$ error, it must fail on $E$.
\end{proof}

\paragraph{Leading logical failure probability}
For a fixed code of distance $d=2t+1$, let $\mathcal L_d$ be the set of supports of minimum-weight binary logical words. By Corollary~\ref{cor:forced}, the decoder's failing supports at weight $t+1$ are precisely the distinct subsets counted by
\begin{align}
 A_d=\left|\bigcup_{\Lambda\in\mathcal L_d}
          \{E\subseteq\Lambda:\ |E|=t+1\}\right|.
\end{align}
With an ideal syndrome and independent bit flips of probability $p$, each such support occurs with probability $p^{t+1}(1-p)^{n-t-1}$. Since the decoder corrects all lighter errors, its logical failure probability satisfies
\begin{align}
 P_{\mathrm{fail}}(p)=A_d p^{t+1}+O(p^{t+2})\qquad(p\to0).
\end{align}

The complement argument~\cite[Sec.~VII]{hardness} used in Corollary~\ref{cor:forced} makes each of these failures unavoidable for a full-radius binary decoder. Hence $A_d$ is the smallest possible leading coefficient in this class. To see why minimum-weight decoding also attains this bound, consider a weight-$(t+1)$ error on which it fails. Its correction has weight at most $t+1$ and opposite parity, hence weight at most $t$. Their sum is a nontrivial logical word of weight at least $d=2t+1$. Equality forces disjoint supports, placing the error in the union above. For related counts of error patterns contributing to logical failure at low noise, see Refs.~\cite{fowler,forlivesi}.

\section{Faulty extraction and destructive logical readout}
We assume a correctly encoded input and the embedding and locality hypotheses of Theorem~\ref{thm:fullpoly}. We count faults over the entire experiment, including the terminal data measurements. A faulty preparation, idle, or gate applies a Pauli to its participating qubits after the ideal operation. A two-qubit gate counts as one faulty location even when the Pauli acts on both qubits. A faulty readout flips the bit reported by an ideal projective measurement. Classical processing is exact.

Direct destructive $Z$ readout of a CSS code has circuit distance $d_X$ (the $T=0$ case of Theorem~\ref{thm:readout}). A memory may already have undergone $T$ rounds of check extraction by the time it is read out. A single ancilla fault during those rounds affects several data qubits. We use the verification records to account for this propagation and preserve the direct-readout distance while decoding the final word with one call to the spatial decoder.

In each extraction round, we partition the checks into groups so that no two checks in the same group act on the same data qubit. We complete all data couplings for one group before starting the next. Within each group, the couplings for distinct checks commute, so we can analyze fault propagation one check at a time. For fixed $q,r$, each check in an independent local generating set overlaps only a bounded number of others, so a coloring of the overlap graph schedules the bounded-depth check circuits in constant depth per round.

\subsection{A circuit for any local Pauli generator}
Write the measured generator, up to its known sign, as $G=\bigotimes_{i=1}^w P_i$, where locality gives $w\le q(r+1)^2$. In Shor-style extraction~\cite{shor,divshor}, one cat qubit controls each $P_i$. On a computational-basis branch with bit pattern $a$, the controls apply $P^a=\bigotimes_i P_i^{a_i}$ to the data. The complementary pattern applies $G P^a$, so the two patterns specify the same frame modulo the measured stabilizer. We can thus infer the data Pauli frame from the pairwise $ZZ$ measurement outcomes on the cat qubits~\cite{brooks}.

Prepare the $w$ controls in $|+\rangle$ and choose a tree on them. A verification pass measures $ZZ$ on every tree edge in a fixed order. For each edge, prepare a target in $|0\rangle$, apply a CNOT from each endpoint into the target, and measure the target in $Z$. For $w\ge2$, a fault-free first pass projects the controls onto a cat state supported on the two complementary bit patterns with the measured edge parities. With $u_w=\lfloor w/2\rfloor$, perform $N_{\mathrm{pass}}=u_w^2$ passes and retain all edge reports. Each pass covers the $w-1$ tree edges, giving $(w-1)u_w^2$ pair measurements per generator. A single target can serve every edge, with each reset counted as the next target preparation. The preparation and verification locations include cat preparations, cat idles through the last pass (including between passes), target preparations and readouts, and verification gates. Later cat idles are counted separately. Each control then applies its controlled $P_i$ once and is measured in $X$.

For $w\ge2$, we take a plurality vote over the complete edge-report vectors from all passes, breaking ties deterministically. From the selected edge parities we estimate the final cat bit pattern $a$ up to a global bit flip. To construct the estimate $b$, set the root bit to zero. Along each edge, copy the parent bit to the child for even parity and flip it for odd parity. The estimated data frame is $P^b$ modulo $G$. For a weight-one check, we set $b=0$ without any pair measurements.

\begin{lemma}[Frame from a tree record]\label{lem:tree}
If $a$ is the final cat bit pattern on a computational-basis branch and $f$ preparation or verification locations are faulty, then
\begin{align}
\delta(a,b):=\min\{\wt(a+b),w-\wt(a+b)\}\le f .
\end{align}
\end{lemma}
\begin{proof}
Fix the Pauli faults. For $w\ge2$, each first-pass report gives the initial parity of its two endpoints up to a flip determined by the faults. The tree parities therefore select two complementary initial patterns. Both branches survive the subsequent parity measurements for the realized record. Pauli faults preserve their complementarity and equal amplitude magnitudes but can change their relative sign. Follow either branch. A preparation or verification fault toggles at most one cat bit: the cat qubits are CNOT controls, and an error on their common target can propagate back to a control only as a phase error.

If $f\ge u_w$, the bound follows from $\delta(a,b)\le u_w$, including for $w=1$. Suppose $f<u_w$. Following Brooks and Preskill~\cite[Secs.~IV C and V B]{brooks}, count the fault-free passes. At least $N_{\mathrm{pass}}-f$ passes are fault-free, and they yield at most $f+1$ distinct reports because only a fault can change the cat pattern. Since $u_w\ge f+1$, we have $N_{\mathrm{pass}}-f=u_w^2-f>f(f+1)$. Some report thus occurs on at least $f+1$ fault-free passes. The selected report occurs at least $f+1$ times in total. Since at most $f$ passes contain a fault, at least one fault-free pass yields the selected report.

Fix such a pass and let $a_*$ be the true cat bit pattern on the chosen branch at its end. The pass reports the exact parity on every tree edge, so $a_*$ and the reconstructed pattern $b$ agree on all edge parities. Since the tree is connected, $a_*=b$ or $a_*=b+\mathbf{1}$. Let $f'$ count the faults after this pass through the end of verification. Ideal pair measurements preserve the branch's bit pattern, and each fault toggles at most one cat bit. The final pattern $a$ therefore differs from $a_*$ on at most $f'$ bits. Taking the smaller distance to $b$ and its complement gives
\begin{align}
\delta(a,b)
&=\min\{\wt(a+b),
\wt(a+b+\mathbf{1})\}
\notag \\
&\le \wt(a+a_*)\le f'\le f .
\qedhere
\end{align}
\end{proof}

\paragraph{Propagation to the data}
Consider a single check gadget $g$. The two complementary cat branches apply $P^a$ and $P^aG$ to the data. Conditioning on the cat readouts in the $X$ basis gives an operator proportional to $P^a(I\pm G)$, with the sign set by the readouts and the relative phase of the branches. Under the Pauli fault model, the correctly encoded input acquires only a Pauli byproduct from faults and preceding checks. The data therefore lie in a definite eigenspace of $G$. On this eigenspace the realized projector acts as the identity, so the gadget contributes the Pauli byproduct $P^a$.

Recording the estimate $P^b$ in the classical frame leaves the residual Pauli $P^{a+b}$. Each mismatched bit contributes one factor $P_i$ on a distinct data qubit, and multiplication by $G$ exchanges the mismatched and matched positions. The smaller of the two supports therefore has size $\delta(a,b)$. By Lemma~\ref{lem:tree}, this is at most the number $f_g$ of preparation and verification faults in gadget $g$.

Each remaining faulty location can add at most one qubit to the residual support. A fault at a controlled-$P_i$ gate acts on its cat control and one data qubit after their only coupling. The faulty control has no subsequent coupling to the data. A pre-existing data Pauli can propagate back to a control only as a phase error. Thus faults on data qubits, at coupling gates, or during verified cat idles or readouts obey the same one-qubit bound for arbitrary Pauli factors $P_i$. Multiplying the residual representatives over all checks and rounds gives a data Pauli whose weight, modulo stabilizers, is at most the total number of faults so far.

\subsection{Reading all logical bits of a planar CSS code}
Consider a CSS code encoding at least one logical qubit, with binary check matrices $H_X,H_Z$. Let $b_Z$ record the known signs of the $Z$ checks, with bit $1$ for a negative sign. The $X$ distance $d_X$ is the minimum weight of a word in $\ker H_Z\setminus\operatorname{row}H_X$. Exchanging $X$ and $Z$ defines $d_Z$, and the code distance is $d=\min(d_X,d_Z)$.

The logical label is the list of input eigenvalues in the measured logical basis. For a given input, a history specifies the faults and a joint measurement outcome of nonzero probability. The full record consists of the pair reports, the individual cat readouts in the $X$ basis, and the terminal data bits. The circuit distance is the minimum of $k_0+k_1$ over pairs of histories with different logical labels and the same full record, where $k_i$ counts the faulty locations in history $i$.

\begin{theorem}[Noisy destructive CSS readout]\label{thm:readout}
Start in a joint eigenstate of a complete independent set of logical $Z$ observables. Measure both types of stabilizer generators for $T$ rounds using the tree circuit and grouped coupling order above, then measure all data qubits in $Z$. If the total number $k$ of faulty locations, including terminal measurements, satisfies $2k<d$, the pair reports and terminal bits suffice to recover every input logical $Z$ eigenvalue in deterministic polynomial time. The circuit distance is $d_X$. Exchanging the bases gives the same recovery guarantee for logical $X$ readout, with circuit distance $d_Z$.
\end{theorem}
\begin{proof}
The decoder does not use the stabilizer outcomes inferred from the cat $X$ readouts. All gates and measurement bases are fixed in advance, so the decoder can process the stored pair reports after the final measurements. It estimates the frame of each gadget, combines the frames, and adds their net $X$ component to the terminal bits. Write the adjusted word as $y=x+e$, where $x$ is an ideal terminal word for the input label. Before the terminal measurements, the residual Pauli has a representative of weight at most the number of faults up to that point. Since stabilizers act trivially on the encoded input, we may use this representative to count bit flips. Its $X$ component flips the corresponding bits of $x$, and each faulty terminal measurement can flip one further bit. Thus $\wt(e)\le k$.

The ideal word satisfies $H_Zx=b_Z$, so the decoder obtains the exact bit-flip syndrome as $H_Zy+b_Z=H_Ze$. It calls the spatial decoder of Theorem~\ref{thm:fullpoly} with this syndrome for the $Z$ checks and zero syndrome for the $X$ checks. When $2k<d$, the correction agrees with the pure $X$ error up to a stabilizer. Its $X$ component $c_X$ satisfies $e+c_X\in\operatorname{row}H_X$, so evaluating the logical $Z$ parities on $y+c_X$ gives the same eigenvalues as on $x$. For fixed $q,r$ and $N_g$ generators per round, frame estimation and adjustment take $O(TN_g+n)$ operations before the single spatial decoding call. The final parity evaluations are binary inner products.

For the distance bound, two histories with the same full record yield the same adjusted word $y=x_0+e_0=x_1+e_1$. Since $H_Zx_0=H_Zx_1=b_Z$, we have $x_0+x_1\in\ker H_Z$. The two input labels differ on at least one logical $Z$ parity, so $x_0+x_1\notin\operatorname{row}H_X$. The definition of $d_X$ then gives
\begin{align}
d_X &\le\wt(x_0+x_1)=\wt(e_0+e_1)
\notag \\
&\le\wt(e_0)+\wt(e_1)\le k_0+k_1 .
\end{align}
To attain the bound, choose inputs related by a weight-$d_X$ logical $X$ operator $L_X$. Their labels differ because $L_X$ anticommutes with at least one of the independent logical $Z$ observables. For fault-free extraction, $L_X$ commutes up to sign with each conditional operator $P^a(I\pm G)$. The same ancilla record thus occurs with the same probability for both inputs, and the resulting data states are still related by $L_X$. Their terminal outcomes can be paired so that they differ exactly on its support. Flipping those $d_X$ reported bits in one history makes the full records identical. This gives circuit distance $d_X$ for $Z$ readout and, by exchange of bases, $d_Z$ for $X$ readout.
\end{proof}

\paragraph{Differing-location convention}
The sum of the two fault counts charges a fault shared by both histories twice. We now show that the same circuit distances hold when only locations with different fault labels contribute. Let $D$ count these locations, treating a fault-free location as having the identity label and a readout fault as a flip of the reported bit.

Fix two histories with the same full record and different logical labels. In gadget $g$, let $\Delta_g$ count the differing preparation and verification locations. We bound the difference between the two final cat patterns up to complementation. If $\Delta_g\ge u_w$, their distance is already at most $u_w\le\Delta_g$. Otherwise, among the $N_{\mathrm{pass}}>\Delta_g$ passes there is a pass $p$ with identical fault labels in the two histories. Its report vector has the form $\mathbf m_p=M_{\mathrm{tree}}a_p+\eta_p$, where $a_p$ is the initial pattern of that pass, $M_{\mathrm{tree}}$ is the binary edge--vertex incidence matrix, and the offset $\eta_p$ depends only on faults within the pass. Equal reports and equal offsets give equal edge parities. Since the tree is connected, the initial patterns of that pass agree up to complementation. Common faults preserve this relation during the pass, and each subsequent differing location can change at most one relative cat bit. The final patterns differ on at most $\Delta_g$ bits up to complementation.

Complementing a gadget's pattern multiplies its data frame by a stabilizer. At the remaining locations, identical Pauli faults cancel in the relative Pauli frame because both histories use the same Clifford gates, and identical readout flips cancel in the bitwise difference. Summing the gadget bounds and counting at most one data-bit difference per remaining differing location gives $\wt(e_0+e_1+h)\le D$ for some $h\in\operatorname{row}H_X$. As above, $e_0+e_1=x_0+x_1$ represents a nontrivial logical $X$, so $d_X\le\wt(e_0+e_1+h)\le D$. The pair of histories constructed in the proof differs at exactly $d_X$ terminal measurements and attains this bound. Exchanging the bases gives the corresponding result for $X$ readout.

\section{Discussion}\label{sec:discussion}

At each cut, the worst-case count allows up to $K=8qr^2$ nonidentity Paulis on each of the four inherited boundaries and up to $K$ more on the separating strip. Counting their positions and labels gives a factor of $(3n)^{5K}$ in the trial bound. For the triangular $6.6.6$ patch~\cite{sahay} of distance $d=2t+1$, we take sites $0\le j\le i\le3t$, with face centers at $i+j\equiv2\pmod3$ and one qubit at each remaining site. The qubits of each face lie among the sites displaced from its center by $\pm(1,0)$, $\pm(0,1)$, or $\pm(1,1)$, giving a support diameter of at most two in the maximum norm. Thus $q=1$ and $r=2$ give $K=32$ and a factor of $(3n)^{160}$. Even for this low-density embedding, the resulting upper bound gives little information about practical runtimes.

Consider binary decoding on a three-column strip centered on $i=i_0$ in the triangular $6.6.6$ patch, in place of the two-column cut for $r=2$. For a fixed strip weight cap $\kappa$, the checks contained in this strip reduce the candidate bound from $O(d^\kappa)$ to $O(d^{\lfloor\kappa/2\rfloor})$. The faces centered at $(i_0,j)$ with $i_0+j\equiv2\pmod3$ cover rows $j\pm1$ in the middle column, $j-1,j$ on the left, and $j,j+1$ on the right, wherever those sites belong to the patch. Retaining only faces contained in the strip gives a disjoint cover except for $O(1)$ qubits at its ends. The binary syndrome identifies all odd-parity faces, of which there are at most $\kappa$ in any feasible assignment. Each occupied even-parity face contains at least two errors, so at most $\lfloor\kappa/2\rfloor$ such faces need be chosen among $O(d)$ possibilities. The assignments on the chosen and odd-parity faces and the uncovered qubits contribute only a constant factor. Among feasible candidates that induce the same syndrome equations in both children, it suffices to keep one of minimum strip weight. Improving the worst-case exponent by this observation requires bounding the number of distinct pairs of induced syndromes and finding their representatives without enumerating every candidate.

The readout guarantee counts faults across all extraction rounds and the final measurement together. Extending it to a memory operated at a fixed fault rate would require controlling the accumulation of errors across rounds. The stabilizer outcomes inferred from the cat $X$ readouts provide a syndrome history that a memory decoder could use for this purpose.

For an asymmetric CSS code, the efficient readout guarantee uses $d=\min(d_X,d_Z)$ even when the circuit distance is larger. For $Z$ readout, a closure test restricted to the $X$ sector would allow rectangles that support a logical $Z$ but no logical $X$. The first cut, however, can still obstruct the light-strip proof. Consider the repetition code with nearest-neighbor $ZZ$ checks on a $\lambda\times\lambda$ grid with $\lambda$ even. Here $d_Z=1$, and any commuting $X$ pattern is constant on the connected grid, so $d_X=\lambda^2$. Every proper subrectangle passes the proposed closure test, but the root must be split. One checkerboard sublattice minus one site has weight $d_X/2-1$ and at least $\lambda/2-1$ errors in every row and column. For sufficiently large $\lambda$, every width-one cut therefore exceeds the fixed strip budget. Majority decoding still corrects every bit-flip pattern of weight below $d_X/2$, so this example rules out extending the light-strip argument to that radius by changing the closure test alone.

\begin{acknowledgments}
T.~H. is supported by JSPS KAKENHI Grant No. JP24K00630.  
\end{acknowledgments} 

\section*{Data availability}
No data were created or analyzed in this study.

\section*{AI use disclosure}
OpenAI's ChatGPT (GPT-6.2 Astra) assisted in developing the proofs and in revising the manuscript. The author verified the results and takes full responsibility for the manuscript.

\appendix
\section{Distance bound for an uncorrectable rectangle}\label{app:rectangle-bound}
Let $R$ be an uncorrectable rectangle with longer side $\ell\ge2r$. A square of side $\ell$ enclosing $R$ contains the support of a nontrivial logical Pauli and is therefore uncorrectable. For one qubit per lattice point, Haah and Preskill's square criterion gives correctability whenever $4r(\ell+2r)<d$~\cite[Appendix A, Lemma 15]{haahpreskill}, with interaction range $r+1$ in their convention. For up to $q$ qubits per point, suppose that $4qr(\ell+2r)<d$. Start with the central square whose side $s_0\in\{1,\ldots,2r\}$ is congruent to $\ell$ modulo $2r$. It contains at most $qs_0^2\le4qr^2<d$ qubits and is correctable. Add $r$ layers on each side at every step until the side length reaches $\ell$.

At each step, let $M$ be the enlarged square of side $s$ and $A$ its inner band of width $r$. Removing $A$ leaves the preceding square, which is correctable by induction. Define both boundaries using the supplied generators. Every qubit of $M$ sharing a generator with the exterior lies in $A$, so the inner boundary satisfies $\partial_-M\subseteq A$. Likewise, the exterior boundary $\partial_+M=\Gamma(M)$ lies in the outer band of width $r$. Counting the lattice points in these bands gives
\begin{align}
|A|&\le q[s^2-(s-2r)^2]=4qr(s-r),\\
|\partial_+M|&\le q[(s+2r)^2-s^2]=4qr(s+r).
\end{align}
The bounds also hold at the edge of the patch, where exterior lattice points may carry no qubits. Since $s\le\ell$, both sets have fewer than $d$ qubits. Thus $A$, $\partial_+M$, and $M\setminus A$ are each correctable, and the expansion lemma gives correctability of $M$~\cite[Appendix A, Lemma 14]{haahpreskill}. Induction up to $s=\ell$ would make the enclosing square correctable, contradicting the logical Pauli supported on $R$. Hence $d\le4qr(\ell+2r)$.

\bibliography{references}

\begin{thebibliography}{24}%
\makeatletter
\providecommand \@ifxundefined [1]{%
 \@ifx{#1\undefined}
}%
\providecommand \@ifnum [1]{%
 \ifnum #1\expandafter \@firstoftwo
 \else \expandafter \@secondoftwo
 \fi
}%
\providecommand \@ifx [1]{%
 \ifx #1\expandafter \@firstoftwo
 \else \expandafter \@secondoftwo
 \fi
}%
\providecommand \natexlab [1]{#1}%
\providecommand \enquote  [1]{``#1''}%
\providecommand \bibnamefont  [1]{#1}%
\providecommand \bibfnamefont [1]{#1}%
\providecommand \citenamefont [1]{#1}%
\providecommand \href@noop [0]{\@secondoftwo}%
\providecommand \href [0]{\begingroup \@sanitize@url \@href}%
\providecommand \@href[1]{\@@startlink{#1}\@@href}%
\providecommand \@@href[1]{\endgroup#1\@@endlink}%
\providecommand \@sanitize@url [0]{\catcode `\\12\catcode `\$12\catcode
  `\&12\catcode `\#12\catcode `\^12\catcode `\_12\catcode `\%12\relax}%
\providecommand \@@startlink[1]{}%
\providecommand \@@endlink[0]{}%
\providecommand \url  [0]{\begingroup\@sanitize@url \@url }%
\providecommand \@url [1]{\endgroup\@href {#1}{\urlprefix }}%
\providecommand \urlprefix  [0]{URL }%
\providecommand \Eprint [0]{\href }%
\providecommand \doibase [0]{https://doi.org/}%
\providecommand \selectlanguage [0]{\@gobble}%
\providecommand \bibinfo  [0]{\@secondoftwo}%
\providecommand \bibfield  [0]{\@secondoftwo}%
\providecommand \translation [1]{[#1]}%
\providecommand \BibitemOpen [0]{}%
\providecommand \bibitemStop [0]{}%
\providecommand \bibitemNoStop [0]{.\EOS\space}%
\providecommand \EOS [0]{\spacefactor3000\relax}%
\providecommand \BibitemShut  [1]{\csname bibitem#1\endcsname}%
\let\auto@bib@innerbib\@empty
\bibitem [{\citenamefont {Delfosse}\ and\ \citenamefont
  {Nickerson}(2021)}]{dn}%
  \BibitemOpen
  \bibfield  {author} {\bibinfo {author} {\bibfnamefont {N.}~\bibnamefont
  {Delfosse}}\ and\ \bibinfo {author} {\bibfnamefont {N.~H.}\ \bibnamefont
  {Nickerson}},\ }\bibfield  {title} {\bibinfo {title} {Almost-linear time
  decoding algorithm for topological codes},\ }\href
  {https://doi.org/10.22331/q-2021-12-02-595} {\bibfield  {journal} {\bibinfo
  {journal} {{Quantum}}\ }\textbf {\bibinfo {volume} {5}},\ \bibinfo {pages}
  {595} (\bibinfo {year} {2021})}\BibitemShut {NoStop}%
\bibitem [{\citenamefont {Bombin}\ and\ \citenamefont
  {Martin-Delgado}(2006)}]{bombin}%
  \BibitemOpen
  \bibfield  {author} {\bibinfo {author} {\bibfnamefont {H.}~\bibnamefont
  {Bombin}}\ and\ \bibinfo {author} {\bibfnamefont {M.~A.}\ \bibnamefont
  {Martin-Delgado}},\ }\bibfield  {title} {\bibinfo {title} {Topological
  quantum distillation},\ }\href
  {https://doi.org/10.1103/PhysRevLett.97.180501} {\bibfield  {journal}
  {\bibinfo  {journal} {Phys. Rev. Lett.}\ }\textbf {\bibinfo {volume} {97}},\
  \bibinfo {pages} {180501} (\bibinfo {year} {2006})}\BibitemShut {NoStop}%
\bibitem [{\citenamefont {Delfosse}(2014)}]{projection}%
  \BibitemOpen
  \bibfield  {author} {\bibinfo {author} {\bibfnamefont {N.}~\bibnamefont
  {Delfosse}},\ }\bibfield  {title} {\bibinfo {title} {Decoding color codes by
  projection onto surface codes},\ }\href
  {https://doi.org/10.1103/PhysRevA.89.012317} {\bibfield  {journal} {\bibinfo
  {journal} {Phys. Rev. A}\ }\textbf {\bibinfo {volume} {89}},\ \bibinfo
  {pages} {012317} (\bibinfo {year} {2014})}\BibitemShut {NoStop}%
\bibitem [{\citenamefont {Kubica}\ and\ \citenamefont
  {Delfosse}(2023)}]{restriction}%
  \BibitemOpen
  \bibfield  {author} {\bibinfo {author} {\bibfnamefont {A.}~\bibnamefont
  {Kubica}}\ and\ \bibinfo {author} {\bibfnamefont {N.}~\bibnamefont
  {Delfosse}},\ }\bibfield  {title} {\bibinfo {title} {Efficient color code
  decoders in {$d\geq 2$} dimensions from toric code decoders},\ }\href
  {https://doi.org/10.22331/q-2023-02-21-929} {\bibfield  {journal} {\bibinfo
  {journal} {{Quantum}}\ }\textbf {\bibinfo {volume} {7}},\ \bibinfo {pages}
  {929} (\bibinfo {year} {2023})}\BibitemShut {NoStop}%
\bibitem [{\citenamefont {Sahay}\ and\ \citenamefont {Brown}(2022)}]{sahay}%
  \BibitemOpen
  \bibfield  {author} {\bibinfo {author} {\bibfnamefont {K.}~\bibnamefont
  {Sahay}}\ and\ \bibinfo {author} {\bibfnamefont {B.~J.}\ \bibnamefont
  {Brown}},\ }\bibfield  {title} {\bibinfo {title} {Decoder for the triangular
  color code by matching on a{ M\"{o}bius} strip},\ }\href
  {https://doi.org/10.1103/PRXQuantum.3.010310} {\bibfield  {journal} {\bibinfo
   {journal} {PRX Quantum}\ }\textbf {\bibinfo {volume} {3}},\ \bibinfo {pages}
  {010310} (\bibinfo {year} {2022})}\BibitemShut {NoStop}%
\bibitem [{\citenamefont {Walters}\ and\ \citenamefont
  {Turner}(2026)}]{hardness}%
  \BibitemOpen
  \bibfield  {author} {\bibinfo {author} {\bibfnamefont {M.}~\bibnamefont
  {Walters}}\ and\ \bibinfo {author} {\bibfnamefont {M.~L.}\ \bibnamefont
  {Turner}},\ }\href@noop {} {\bibinfo {title} {{Minimum Weight Decoding in the
  Colour Code is NP-hard}}} (\bibinfo {year} {2026}),\ \Eprint
  {https://arxiv.org/abs/2603.04234} {arXiv:2603.04234 [quant-ph]} \BibitemShut
  {NoStop}%
\bibitem [{\citenamefont {Gu}\ \emph {et~al.}(2026{\natexlab{a}})\citenamefont
  {Gu}, \citenamefont {Wang},\ and\ \citenamefont {Kubica}}]{guhard}%
  \BibitemOpen
  \bibfield  {author} {\bibinfo {author} {\bibfnamefont {S.}~\bibnamefont
  {Gu}}, \bibinfo {author} {\bibfnamefont {L.}~\bibnamefont {Wang}},\ and\
  \bibinfo {author} {\bibfnamefont {A.}~\bibnamefont {Kubica}},\ }\href@noop {}
  {\bibinfo {title} {{The color code, the surface code, and the transversal
  CNOT: NP-hardness of minimum-weight decoding}}} (\bibinfo {year}
  {2026}{\natexlab{a}}),\ \Eprint {https://arxiv.org/abs/2603.22064}
  {arXiv:2603.22064 [quant-ph]} \BibitemShut {NoStop}%
\bibitem [{\citenamefont {Walters}(2026)}]{walters}%
  \BibitemOpen
  \bibfield  {author} {\bibinfo {author} {\bibfnamefont {M.}~\bibnamefont
  {Walters}},\ }\href@noop {} {\bibinfo {title} {{Approximately Decoding the
  Colour Code}}} (\bibinfo {year} {2026}),\ \Eprint
  {https://arxiv.org/abs/2606.18035} {arXiv:2606.18035 [quant-ph]} \BibitemShut
  {NoStop}%
\bibitem [{\citenamefont {Gu}\ \emph {et~al.}(2026{\natexlab{b}})\citenamefont
  {Gu}, \citenamefont {Wang},\ and\ \citenamefont {Kubica}}]{gu}%
  \BibitemOpen
  \bibfield  {author} {\bibinfo {author} {\bibfnamefont {S.}~\bibnamefont
  {Gu}}, \bibinfo {author} {\bibfnamefont {L.}~\bibnamefont {Wang}},\ and\
  \bibinfo {author} {\bibfnamefont {A.}~\bibnamefont {Kubica}},\ }\href@noop {}
  {\bibinfo {title} {{A polynomial-time approximation scheme for minimum-weight
  decoding of topological codes}}} (\bibinfo {year} {2026}{\natexlab{b}}),\
  \Eprint {https://arxiv.org/abs/2606.18145} {arXiv:2606.18145 [quant-ph]}
  \BibitemShut {NoStop}%
\bibitem [{\citenamefont {Bravyi}\ and\ \citenamefont
  {Terhal}(2009)}]{cleaning}%
  \BibitemOpen
  \bibfield  {author} {\bibinfo {author} {\bibfnamefont {S.}~\bibnamefont
  {Bravyi}}\ and\ \bibinfo {author} {\bibfnamefont {B.}~\bibnamefont
  {Terhal}},\ }\bibfield  {title} {\bibinfo {title} {A no-go theorem for a
  two-dimensional self-correcting quantum memory based on stabilizer codes},\
  }\href {https://doi.org/10.1088/1367-2630/11/4/043029} {\bibfield  {journal}
  {\bibinfo  {journal} {New Journal of Physics}\ }\textbf {\bibinfo {volume}
  {11}},\ \bibinfo {pages} {043029} (\bibinfo {year} {2009})}\BibitemShut
  {NoStop}%
\bibitem [{\citenamefont {Haah}\ and\ \citenamefont
  {Preskill}(2012)}]{haahpreskill}%
  \BibitemOpen
  \bibfield  {author} {\bibinfo {author} {\bibfnamefont {J.}~\bibnamefont
  {Haah}}\ and\ \bibinfo {author} {\bibfnamefont {J.}~\bibnamefont
  {Preskill}},\ }\bibfield  {title} {\bibinfo {title} {Logical-operator
  tradeoff for local quantum codes},\ }\href
  {https://doi.org/10.1103/PhysRevA.86.032308} {\bibfield  {journal} {\bibinfo
  {journal} {Phys. Rev. A}\ }\textbf {\bibinfo {volume} {86}},\ \bibinfo
  {pages} {032308} (\bibinfo {year} {2012})}\BibitemShut {NoStop}%
\bibitem [{\citenamefont {Tansuwannont}\ and\ \citenamefont
  {Leung}(2021)}]{tansuwannontleung2021parity}%
  \BibitemOpen
  \bibfield  {author} {\bibinfo {author} {\bibfnamefont {T.}~\bibnamefont
  {Tansuwannont}}\ and\ \bibinfo {author} {\bibfnamefont {D.}~\bibnamefont
  {Leung}},\ }\bibfield  {title} {\bibinfo {title} {Fault-tolerant quantum
  error correction using error weight parities},\ }\href
  {https://doi.org/10.1103/PhysRevA.104.042410} {\bibfield  {journal} {\bibinfo
   {journal} {Phys. Rev. A}\ }\textbf {\bibinfo {volume} {104}},\ \bibinfo
  {pages} {042410} (\bibinfo {year} {2021})}\BibitemShut {NoStop}%
\bibitem [{\citenamefont {Tansuwannont}\ and\ \citenamefont
  {Leung}(2022)}]{tansuwannontleung2022capped}%
  \BibitemOpen
  \bibfield  {author} {\bibinfo {author} {\bibfnamefont {T.}~\bibnamefont
  {Tansuwannont}}\ and\ \bibinfo {author} {\bibfnamefont {D.}~\bibnamefont
  {Leung}},\ }\bibfield  {title} {\bibinfo {title} {Achieving fault tolerance
  on capped color codes with few ancillas},\ }\href
  {https://doi.org/10.1103/PRXQuantum.3.030322} {\bibfield  {journal} {\bibinfo
   {journal} {PRX Quantum}\ }\textbf {\bibinfo {volume} {3}},\ \bibinfo {pages}
  {030322} (\bibinfo {year} {2022})}\BibitemShut {NoStop}%
\bibitem [{\citenamefont {Dennis}\ \emph {et~al.}(2002)\citenamefont {Dennis},
  \citenamefont {Kitaev}, \citenamefont {Landahl},\ and\ \citenamefont
  {Preskill}}]{dennis}%
  \BibitemOpen
  \bibfield  {author} {\bibinfo {author} {\bibfnamefont {E.}~\bibnamefont
  {Dennis}}, \bibinfo {author} {\bibfnamefont {A.}~\bibnamefont {Kitaev}},
  \bibinfo {author} {\bibfnamefont {A.}~\bibnamefont {Landahl}},\ and\ \bibinfo
  {author} {\bibfnamefont {J.}~\bibnamefont {Preskill}},\ }\bibfield  {title}
  {\bibinfo {title} {{Topological quantum memory}},\ }\href
  {https://doi.org/10.1063/1.1499754} {\bibfield  {journal} {\bibinfo
  {journal} {J. Math. Phys.}\ }\textbf {\bibinfo {volume} {43}},\ \bibinfo
  {pages} {4452} (\bibinfo {year} {2002})}\BibitemShut {NoStop}%
\bibitem [{\citenamefont {Chamberland}\ \emph {et~al.}(2020)\citenamefont
  {Chamberland}, \citenamefont {Kubica}, \citenamefont {Yoder},\ and\
  \citenamefont {Zhu}}]{flags}%
  \BibitemOpen
  \bibfield  {author} {\bibinfo {author} {\bibfnamefont {C.}~\bibnamefont
  {Chamberland}}, \bibinfo {author} {\bibfnamefont {A.}~\bibnamefont {Kubica}},
  \bibinfo {author} {\bibfnamefont {T.~J.}\ \bibnamefont {Yoder}},\ and\
  \bibinfo {author} {\bibfnamefont {G.}~\bibnamefont {Zhu}},\ }\bibfield
  {title} {\bibinfo {title} {Triangular color codes on trivalent graphs with
  flag qubits},\ }\href {https://doi.org/10.1088/1367-2630/ab68fd} {\bibfield
  {journal} {\bibinfo  {journal} {New Journal of Physics}\ }\textbf {\bibinfo
  {volume} {22}},\ \bibinfo {pages} {023019} (\bibinfo {year}
  {2020})}\BibitemShut {NoStop}%
\bibitem [{\citenamefont {Chamberland}\ and\ \citenamefont
  {Beverland}(2018)}]{cbflag}%
  \BibitemOpen
  \bibfield  {author} {\bibinfo {author} {\bibfnamefont {C.}~\bibnamefont
  {Chamberland}}\ and\ \bibinfo {author} {\bibfnamefont {M.~E.}\ \bibnamefont
  {Beverland}},\ }\bibfield  {title} {\bibinfo {title} {Flag fault-tolerant
  error correction with arbitrary distance codes},\ }\href
  {https://doi.org/10.22331/q-2018-02-08-53} {\bibfield  {journal} {\bibinfo
  {journal} {{Quantum}}\ }\textbf {\bibinfo {volume} {2}},\ \bibinfo {pages}
  {53} (\bibinfo {year} {2018})}\BibitemShut {NoStop}%
\bibitem [{\citenamefont {Chao}\ and\ \citenamefont
  {Reichardt}(2020)}]{crflag}%
  \BibitemOpen
  \bibfield  {author} {\bibinfo {author} {\bibfnamefont {R.}~\bibnamefont
  {Chao}}\ and\ \bibinfo {author} {\bibfnamefont {B.~W.}\ \bibnamefont
  {Reichardt}},\ }\bibfield  {title} {\bibinfo {title} {Flag fault-tolerant
  error correction for any stabilizer code},\ }\href
  {https://doi.org/10.1103/PRXQuantum.1.010302} {\bibfield  {journal} {\bibinfo
   {journal} {PRX Quantum}\ }\textbf {\bibinfo {volume} {1}},\ \bibinfo {pages}
  {010302} (\bibinfo {year} {2020})}\BibitemShut {NoStop}%
\bibitem [{\citenamefont {Shor}(1996)}]{shor}%
  \BibitemOpen
  \bibfield  {author} {\bibinfo {author} {\bibfnamefont {P.~W.}\ \bibnamefont
  {Shor}},\ }\bibfield  {title} {\bibinfo {title} {Fault-tolerant quantum
  computation},\ }in\ \href {https://doi.org/10.1109/SFCS.1996.548464} {\emph
  {\bibinfo {booktitle} {Proceedings of 37th Conference on Foundations of
  Computer Science}}}\ (\bibinfo {year} {1996})\ pp.\ \bibinfo {pages}
  {56--65}\BibitemShut {NoStop}%
\bibitem [{\citenamefont {DiVincenzo}\ and\ \citenamefont
  {Shor}(1996)}]{divshor}%
  \BibitemOpen
  \bibfield  {author} {\bibinfo {author} {\bibfnamefont {D.~P.}\ \bibnamefont
  {DiVincenzo}}\ and\ \bibinfo {author} {\bibfnamefont {P.~W.}\ \bibnamefont
  {Shor}},\ }\bibfield  {title} {\bibinfo {title} {Fault-tolerant error
  correction with efficient quantum codes},\ }\href
  {https://doi.org/10.1103/PhysRevLett.77.3260} {\bibfield  {journal} {\bibinfo
   {journal} {Phys. Rev. Lett.}\ }\textbf {\bibinfo {volume} {77}},\ \bibinfo
  {pages} {3260} (\bibinfo {year} {1996})}\BibitemShut {NoStop}%
\bibitem [{\citenamefont {DiVincenzo}\ and\ \citenamefont
  {Aliferis}(2007)}]{da}%
  \BibitemOpen
  \bibfield  {author} {\bibinfo {author} {\bibfnamefont {D.~P.}\ \bibnamefont
  {DiVincenzo}}\ and\ \bibinfo {author} {\bibfnamefont {P.}~\bibnamefont
  {Aliferis}},\ }\bibfield  {title} {\bibinfo {title} {Effective fault-tolerant
  quantum computation with slow measurements},\ }\href
  {https://doi.org/10.1103/PhysRevLett.98.020501} {\bibfield  {journal}
  {\bibinfo  {journal} {Phys. Rev. Lett.}\ }\textbf {\bibinfo {volume} {98}},\
  \bibinfo {pages} {020501} (\bibinfo {year} {2007})}\BibitemShut {NoStop}%
\bibitem [{\citenamefont {Brooks}\ and\ \citenamefont
  {Preskill}(2013)}]{brooks}%
  \BibitemOpen
  \bibfield  {author} {\bibinfo {author} {\bibfnamefont {P.}~\bibnamefont
  {Brooks}}\ and\ \bibinfo {author} {\bibfnamefont {J.}~\bibnamefont
  {Preskill}},\ }\bibfield  {title} {\bibinfo {title} {Fault-tolerant quantum
  computation with asymmetric {Bacon-Shor} codes},\ }\href
  {https://doi.org/10.1103/PhysRevA.87.032310} {\bibfield  {journal} {\bibinfo
  {journal} {Phys. Rev. A}\ }\textbf {\bibinfo {volume} {87}},\ \bibinfo
  {pages} {032310} (\bibinfo {year} {2013})}\BibitemShut {NoStop}%
\bibitem [{\citenamefont {Landahl}\ \emph {et~al.}(2011)\citenamefont
  {Landahl}, \citenamefont {Anderson},\ and\ \citenamefont
  {Rice}}]{landahl488}%
  \BibitemOpen
  \bibfield  {author} {\bibinfo {author} {\bibfnamefont {A.~J.}\ \bibnamefont
  {Landahl}}, \bibinfo {author} {\bibfnamefont {J.~T.}\ \bibnamefont
  {Anderson}},\ and\ \bibinfo {author} {\bibfnamefont {P.~R.}\ \bibnamefont
  {Rice}},\ }\href@noop {} {\bibinfo {title} {{Fault-tolerant quantum computing
  with color codes}}} (\bibinfo {year} {2011}),\ \Eprint
  {https://arxiv.org/abs/1108.5738} {arXiv:1108.5738 [quant-ph]} \BibitemShut
  {NoStop}%
\bibitem [{\citenamefont {Fowler}(2013)}]{fowler}%
  \BibitemOpen
  \bibfield  {author} {\bibinfo {author} {\bibfnamefont {A.~G.}\ \bibnamefont
  {Fowler}},\ }\bibfield  {title} {\bibinfo {title} {Analytic asymptotic
  performance of topological codes},\ }\href
  {https://doi.org/10.1103/PhysRevA.87.040301} {\bibfield  {journal} {\bibinfo
  {journal} {Phys. Rev. A}\ }\textbf {\bibinfo {volume} {87}},\ \bibinfo
  {pages} {040301(R)} (\bibinfo {year} {2013})}\BibitemShut {NoStop}%
\bibitem [{\citenamefont {Forlivesi}\ \emph {et~al.}(2025)\citenamefont
  {Forlivesi}, \citenamefont {Valentini},\ and\ \citenamefont
  {Chiani}}]{forlivesi}%
  \BibitemOpen
  \bibfield  {author} {\bibinfo {author} {\bibfnamefont {D.}~\bibnamefont
  {Forlivesi}}, \bibinfo {author} {\bibfnamefont {L.}~\bibnamefont
  {Valentini}},\ and\ \bibinfo {author} {\bibfnamefont {M.}~\bibnamefont
  {Chiani}},\ }\bibfield  {title} {\bibinfo {title} {Performance {A}nalysis of
  {Q}uantum {CSS} {E}rror-{C}orrecting {C}odes via {M}ac{W}illiams
  {I}dentities},\ }\href {https://doi.org/10.22331/q-2025-12-16-1950}
  {\bibfield  {journal} {\bibinfo  {journal} {{Quantum}}\ }\textbf {\bibinfo
  {volume} {9}},\ \bibinfo {pages} {1950} (\bibinfo {year} {2025})}\BibitemShut
  {NoStop}%
\end{thebibliography}%
\end{document}